\pdfoutput=1
\documentclass{ieeetj}

\AtBeginDocument{\definecolor{tmlcncolor}{cmyk}{0.93,0.59,0.15,0.02}\definecolor{NavyBlue}{RGB}{0,86,125}}
\def\OJlogo{\vspace{-4pt}$<$Society logo(s) and publication title will appear here.$>$}
\def\seclogo{\vspace{10pt}$<$Society logo(s) and publication title will appear here.$>$}
\def\authorrefmark#1{\ensuremath{^{\textbf{#1}}}}
\usepackage{amsmath}
\usepackage{amssymb}
\usepackage{amsthm} %
\usepackage{graphicx}
\usepackage{xcolor}
\usepackage{tikz}
\usepackage{url}
\usepackage{cite} %
\usepackage[colorlinks=false,pdfborder={0 0 0}]{hyperref}
\newlength{\colfigwidth}
\usepackage{booktabs}
\usepackage{siunitx}
\usepackage{tabularx}
\usepackage{subcaption}
\usepackage{cleveref}
\usepackage{balance}
\usetikzlibrary{arrows.meta,positioning}
\newtheorem{theorem}{Theorem}
\newtheorem{definition}[theorem]{Definition}
\newtheorem{corollary}[theorem]{Corollary}
\newtheorem{lemma}[theorem]{Lemma} %
\newtheorem{proposition}[theorem]{Proposition} %
\newcommand{\tabbodyfont}{\fontsize{8}{9.5}\selectfont}
\newcommand{\ci}[2]{{\fontsize{6.5}{8}\selectfont[\num{#1},\,\num{#2}]}} %
\makeatletter
\def\@IEEEproof[#1]{\par\addvspace{3pt \@plus1pt \@minus1pt}\noindent{\itshape #1:}\enspace\ignorespaces}
\makeatother
\newcommand{\Exp}{\mathcal{E}} %
\newcommand{\R}{\mathbb R}
\newcommand{\Lap}{\mathrm{Lap}}
\DeclareMathOperator{\tr}{tr}

\usetikzlibrary{math} 
\usetikzlibrary{calc}
\usetikzlibrary{arrows, decorations.markings, decorations.pathreplacing}

\makeatletter
\def\OJlogo{}\def\seclogo{}
\def\ps@plain{\def\@oddhead{}\def\@evenhead{}\def\@oddfoot{\hfil{\rffont\thepage}\hfil}\let\@evenfoot\@oddfoot}
\let\ps@arxivheadings@orig\ps@headings
\def\ps@headings{\ps@arxivheadings@orig\def\@oddfoot{\hfil{\rffont\thepage}\hfil}\let\@evenfoot\@oddfoot}
\def\receivedfont{\fontsize{1}{1}\selectfont\color{white}}% the empty date line still prints a full stop
\makeatother
\begin{document}

\markboth{}{B\"ackstr\"om and \v{S}terns}

\title{Budgeting Differential Privacy Across Disentangled Speech Components}

\author{Tom B\"ackstr\"om\authorrefmark{1} and D\={a}vis \v{S}terns\authorrefmark{1,2}}
\affil{Department of Information and Communications Engineering, Aalto University, Espoo, Finland}
\affil{Inria Saclay and LIX, \'Ecole Polytechnique, Institut Polytechnique de Paris, Palaiseau, France}
\corresp{Corresponding author: Tom B\"ackstr\"om (email: tom.backstrom@aalto.fi).}
\authornote{This work has been submitted to the IEEE for possible publication. Copyright may be transferred without notice, after which this version may no longer be accessible.}

\begin{abstract}
Privacy-preserving speech processing typically disentangles speech into components such as speaker identity, phonemes, and intonation. However, protecting a single sensitive component is not sufficient, as components may leak information about each other. State-of-the-art neural models also cannot ensure that the utility of the components is preserved in the output, known as the release. We propose privacy protections using differential privacy on all components with a shared privacy budget. The protections are characterized by three properties: no loss, calibrated protection, and non-interaction. This provides optimal, predictable utility. Our experiments with three voice conversion systems from the VoicePrivacy Challenge show that the complete budget raises the equal error rate of an adapted attacker from \qty{20}{\percent} to \qty{25}{\percent} at a cost of \num{1.9} points of word error rate. 
\end{abstract}


\maketitle

\section{Introduction}
\label{sec:intro}

Privacy-protecting speech processing can help shield users from threats such as discrimination, targeting, unwanted attention, extortion, and stalking~\cite{backstrom2025privacy-p1}. Beyond linguistic content, such attacks can use a speaker's acoustic characteristics to infer attributes they may wish to keep secret, such as identity, health status, ethnic or political background, and gender identity~\cite{singh2019profiling-p1}. Protecting privacy is thus not only a legal requirement in many jurisdictions, but also a basis for good service design and an ethical necessity.

\begin{figure}[t]
    \centering
    \footnotesize
    \begin{tikzpicture}[line width=.022cm]
        \def\encshape#1{\draw[rounded corners=.03cm] (#1-.35,-1.05) -- (#1-.35,1.05) -- (#1+.35,.75) -- (#1+.35,-.75) -- cycle;}
        \def\decshape#1{\draw[rounded corners=.03cm] (#1-.35,-.75) -- (#1-.35,.75) -- (#1+.35,1.05) -- (#1+.35,-1.05) -- cycle;}
        \foreach \x/\t/\c in {0/User/black, 1.45/Encoder\\$E$/black, 2.6/{Noise,\\share $\varepsilon_k$}/black, 3.75/Decoder\\$D$/black, 4.85/Release\\(output)/black, 6.1/Attacker or\\auditor $R$/red}
            \node[anchor=north,align=center,text=\c] at (\x,1.95) {\strut\t};
        \begin{scope}[xshift=-.12cm,scale=1.35]
            \draw (0,.13) circle (.13);
            \draw (-.045,.005) -- (-.045,-.08) (.045,.005) -- (.045,-.08);
            \draw[fill=white] (-.25,-.29) .. controls (-.25,.035) and (.25,.035) .. (.25,-.29) -- cycle;
            \foreach \r in {.11,.2,.29} \draw (.12,.13) ++(-25:\r) arc (-25:25:\r);
        \end{scope}
        \draw[->,thick] (.58,0) -- node[above] {$x$} (1.04,0);
        \encshape{1.45}
        \decshape{3.75}
        \draw[red,rounded corners=.03cm] (6.1-.35,-1.05) -- (6.1-.35,1.05) -- (6.1+.35,.75) -- (6.1+.35,-.75) -- cycle;
        \foreach \y/\k in {.5/1,0/2,-.5/3}{
            \draw[->,thick] (1.8,\y) -- (2.44,\y);
            \draw (2.6,\y) circle (.12);
            \draw (2.6-.07,\y) -- (2.6+.07,\y) (2.6,\y-.07) -- (2.6,\y+.07);
            \node[font=\scriptsize] at (2.95,\y+.17) {$\varepsilon_{\k}$};
            \draw[->,thick,dashed] (2.72,\y) -- (3.34,\y);
            \draw[->,thick,dashed,red] (6.45,\y) -- (6.9,\y) node[right] {$\hat y_{\k}$};
        }
        \node at (2.1,-.8) {$y$};
        \node at (3.1,-.8) {$\tilde y$};
        \node (rel) at (4.75,0) {$\tilde x$};
        \draw[->,thick,dashed] (4.1,0) -- (rel.west);
        \draw[->,thick,dashed,red] (rel.east) -- (5.69,0);
        \tikzset{req/.style={decorate,decoration={brace,mirror,amplitude=3pt},thin}}
        \draw[req] (3.40,-1.15) -- (4.10,-1.15) node[midway,below=1pt,xshift=.38cm,anchor=north west] {calibration};
        \draw[req] (1.10,-1.45) -- (4.10,-1.45) node[pos=.27,below=2pt] {no loss: $D(E(x))=x$};
        \draw[req] (3.40,-1.80) -- (6.45,-1.80) node[pos=.6,below=2pt] {retention: $R(D(\tilde y))=\tilde y$};
    \end{tikzpicture}
    \caption{Disentanglement with a complete privacy budget. The encoder $E$ splits the input $x$ into components $y_k$. Each component receives noise with its own share $\varepsilon_k$ of the budget $\varepsilon=\sum_k\varepsilon_k$, and the decoder $D$ builds the release $\tilde x$ from the noisy components $\tilde y$ (dashed lines). An attacker or auditor re-extracts the components, $\hat y=R(\tilde x)$. Braces mark the blocks that the requirements of no loss, calibration, and retention constrain. %
    }
    \label{fig:disentanglement}
\end{figure}
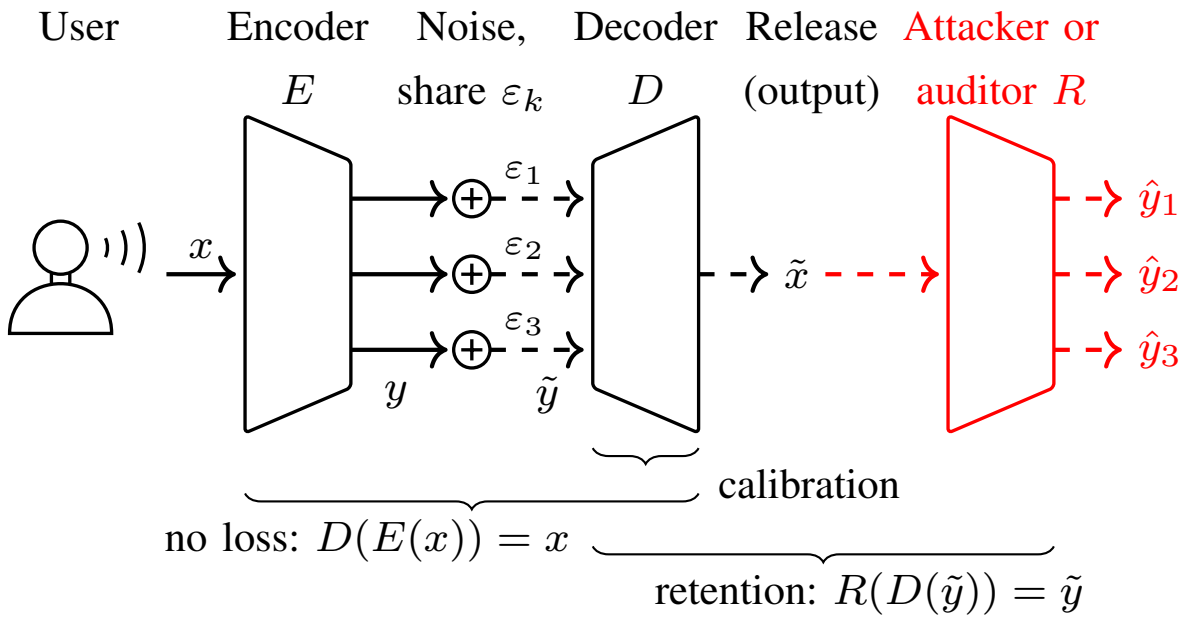

Two principles address this threat. \emph{Disentanglement} aims to split a speech signal into \emph{components} that each describe one attribute, such as the words, the intonation, and the speaker's identity. In neural systems, the components are features computed from the signal; they can carry information about each other and need not add up to the signal. \Cref{fig:disentanglement} illustrates such disentanglement, where an encoder computes the components, additive random noise protects them, and a decoder builds a signal from the result~\cite{aloufi2020privacy-p1}. \emph{Differential privacy} scales the noise to the sensitivity, which is the largest change the secret can cause, and bounds, via a budget $\varepsilon$, how much any output can favor one secret over another~\cite{Dwork06-CNS,Dwork14-AFD}. 

Any protection changes the signal, and that change may lower utility for the intended use, such as speech recognition or listening. We call this the \emph{utility cost} of the protection. Neither disentanglement nor differential privacy alone protects speech at a utility cost that is known in advance. Prior works have mostly protected single components of disentanglement, which we call \emph{selective protection}. Most voice anonymization systems protect only the speaker component to hide identity~\cite{Champion22-DIS}, and attribute protection targets the representations that carry gender~\cite{Noe21-ADS,Stoidis22-GAV,Jaiswal20-PEM} or emotion~\cite{aloufi2020privacy-p1}. Selective protection covers only one part of the signal, but other components may also carry evidence of the attribute. For example, word, phoneme, and fundamental frequency distributions all carry speaker information~\cite{backstrom2025privacydisclosuresimilarityrank, shamsabadi2023diff-p1}. Differential privacy for disentangled speech either protects the speaker component alone, which assumes that the other components do not leak~\cite{Han20-VI,Ngong26-DPV,Tsaprazlis26-CSD}, or protects the feature extractors without stating which attributes reach the output unchanged~\cite{shamsabadi2023diff-p1}. Finally, neural decoders do not reproduce their input even when nothing is edited, and they may mix components, so the effect of an edit on the output is unknown~\cite{aloufi2020privacy-p1,yao2025musa-p1}. In short, only noise protects. Disentanglement can make the utility cost of protection predictable.

We therefore budget for the signal as a whole: a \emph{complete privacy budget} is one differential-privacy budget that accounts for every component and every time window. The novelties of our work are 1.~a framing of disentanglement that is compatible with differential privacy at the level of the whole system, that applies a complete budget for privacy protections (\Cref{sec:objective}), 2.~a proof that three requirements on the decoder, \emph{no loss}, \emph{calibrated protection}, and \emph{non-interaction}, make the utility cost known in advance, as a sum of one term per component and window (\Cref{sec:one,sec:split}), 3.~the division of the budget that minimizes this cost, in closed form (\Cref{sec:alloc}), and 4.~a sensitivity for correlated attributes, defined through a coupling of speakers (\Cref{sec:coupling}). We measure the quantities that the theory needs on three voice-conversion systems from the VoicePrivacy Challenge (\Cref{sec:vc}). %

\section{Background}
\label{sec:related}

Differential privacy is defined with respect to a set $\mathcal N$ of pairs of inputs, the \emph{neighbors}, that differ in the protected attribute~\cite{He14-BLO}. A randomized mechanism $M$ is $\varepsilon$-differentially private with respect to $\mathcal N$ if $\Pr[M(x)\in\mathcal S]\le e^{\varepsilon}\Pr[M(x')\in\mathcal S]$ for every $(x,x')\in\mathcal N$ and every measurable set $\mathcal S$~\cite{Dwork06-CNS,Dwork14-AFD}; a smaller budget $\varepsilon$ means stronger privacy. A function of the output, computed without access to the input, cannot weaken the guarantee (\emph{post-processing}), and the budgets of several mechanisms applied to the same input add up (\emph{composition}). The Laplace mechanism adds noise with independent $\Lap(b)$ coordinates, of density $\frac1{2b}e^{-|t|/b}$, to a function with $\ell_1$ sensitivity $S$; it is $(S/b)$-differentially private. The Gaussian mechanism adds $\mathcal N(0,\sigma^2I)$ noise to a function with $\ell_2$ sensitivity $S$; it satisfies $\rho$-zero-concentrated differential privacy with $\rho=S^2/(2\sigma^2)$, and $\rho$ adds up under composition~\cite{Bun16-CDP}. For data that arrive as a stream, the neighbor relation also fixes the time scale of the secret. Event-level privacy protects a single event, user-level privacy protects everything a user contributes~\cite{Dwork10-CO}, and intermediate notions protect any window of a given length~\cite{Kellaris14-WEV}.

Speech anonymization systems are evaluated in the VoicePrivacy Challenge with automatic speaker verification as the attacker~\cite{panariello2024voiceprivacy-p1}; see~\cite{backstrom2025privacy-p1} for an overview. Attribute protection hides some attributes while keeping the rest: gender, by adversarial training of a speaker representation~\cite{Noe21-ADS} or of an emotion representation~\cite{Jaiswal20-PEM}, or by generating voices of ambiguous gender~\cite{Stoidis22-GAV}; and selected attributes such as emotion, by removing them from a disentangled representation~\cite{aloufi2020privacy-p1}. Voice-conversion systems such as AutoVC~\cite{Qian19-AVC} and SpeechSplit~\cite{Qian20-SSP} separate content, speaker identity, and prosody, but neither reproduce their input exactly nor analyze leakage between the separated streams. Voice indistinguishability adds noise only to the speaker embedding, with a metric form of differential privacy whose protection weakens between dissimilar speakers~\cite{Han20-VI}. Text-to-speech conditioned on a noisy speaker embedding, or on a donor voice chosen by the exponential mechanism, protects the embedding but releases the transcript without noise~\cite{Tsaprazlis26-CSD}. DP-Voxlet defines speaker differential privacy for disentangled representations under the assumption that the components do not leak into each other~\cite{Ngong26-DPV}, and differentially private content and pitch extractors protect the speaker in these features~\cite{shamsabadi2023diff-p1}. We differ from these works in treating every component as a potential leak with its own budget, and in deriving what the decoder must satisfy for the utility cost of the noise to be known.

Perfect reconstruction, the property of transforms that reproduce their input exactly, is standard in speech and audio coding~\cite{backstrom2017speech-p1,bosi2002introduction-p1}, and mixture consistency constrains the estimates of a source-separation network to sum to the observed mixture~\cite{Wisdom19-DCC}. Both aim at signal quality; we use the same property to account for privacy noise.

\section{The objective of privacy protection}
\label{sec:objective}
A privacy-protection system based on disentanglement (see \cref{fig:disentanglement}) takes an input $x$, disentangles it with an encoder $E$ into a representation $y=E(x)$ with components $y_1,\ldots,y_N$, such as phonemes, intonation and the speaker's identity. A mechanism $M$ may protect those components by adding random noise $\varepsilon$ with components $\varepsilon_k$ such that the protected components are $\tilde y_k=y_k + \varepsilon_k$. A decoder $D$ reconstructs a speech signal $x$, known as the \emph{release} $\tilde x=D(\tilde y)$. An attacker or auditor can examine that release by a \emph{re-extraction function} $R$, which recovers one or more components. For example, a speaker recognition system can attempt to re-identify the speaker. 

The pipeline thus contains two pairs of transform-and-invert. First, the decoder inverts the encoder, $D(E(x))=\hat x$; second, re-extraction inverts the decoder, $\hat y=R(D(\tilde y))$. We say that the encoder-decoder pair without noise has \emph{no loss} if $D(E(x))=x$. Similarly, the decoder has \emph{retention} if some re-extraction function can exactly recover components, $R(D(y))=y$. Note that neither perfect reconstruction nor retention implies the other.

The \emph{secret} $a$ is the component to be protected, such as the speaker's identity. Two inputs that differ only in the secret are neighbors, $(x,x')\in\mathcal N$. As a running example, consider a voice assistant that needs the words but not the voice, with a representation having two components: the speaker and the content. %

\begin{definition}[Privacy-protection objective]
\label{def:objective}
A system with a declared budget $\varepsilon$ meets the \emph{privacy-protection objective} if it has (i)~\emph{retention}: there is a re-extraction function $R$ with $R(\tilde x)=\tilde y$ for every value of $\tilde y$, and (ii)~\emph{containment}: the release is $\varepsilon$-differentially private with respect to $\mathcal N$.
\end{definition}

\begin{proposition}[No more and no less]
\label{prop:no-more-no-less}
Let the system have retention. Then, for every $\varepsilon$, the release is $\varepsilon$-differentially private if and only if the protected representation is.
\end{proposition}
\begin{proof}
For a decoder with retention, re-extraction yields the identity $R(D(\tilde y))=\tilde y$. Thus, $\tilde y$ is $\varepsilon$-differentially private if and only if the recovered $\hat y$ is $\varepsilon$-differentially private.
\end{proof}

The decoder thus neither adds protection nor removes it. %
However, components can be correlated such that they carry information about each other.
For example, the phoneme distribution can carry information about the speaker's identity, even when the identity component is protected~\cite{backstrom2025privacydisclosuresimilarityrank}. An attacker can thus recover more information about the protected component than the component's protection would imply. We call the information about the secret in components other than its own \emph{cross-talk}. It comes from correlations in speech, so it exists even in systems that have no component for the secret. Under differential privacy, such a leak removes the guarantee entirely. If component $j$ receives no noise, $\tilde y_j=g_j(x)$, and differs between some neighbors, $g_j(x)\neq g_j(x')$, then the event $\tilde y_j=g_j(x)$ has probability one under $x$ and zero under $x'$, so no finite budget holds, whatever the noise in the other components. %

\begin{definition}[Complete privacy budget]
\label{def:complete}
A budget is \emph{complete} if it accounts for every component: each component $k$ is protected by its own mechanism, with noise that is independent of the other components' noise and a budget share $\varepsilon_k$, and the declared budget is $\varepsilon=\sum_k\varepsilon_k$. A component that is equal for all neighbors has the share $\varepsilon_k=0$ and needs no noise.
\end{definition}

By composition, the protected representation is $\varepsilon$-differentially private even if the components are correlated or dependent, and by post-processing, so is the release for any decoder. A complete budget thus provides containment for any decoder and any data distribution. Retention, in contrast, is a property of the decoder. Neither condition defines the utility cost of the protection. %
The objective thus divides the work: the budget decides containment, the decoder decides retention, and together the encoder and decoder decide the utility cost of the system.

\section{Single component}
\label{sec:one}

We start with the simplest case of \Cref{def:objective}: the mechanism protects the whole representation as one component, so the budget is complete (\Cref{def:complete}). To protect a signal, we first choose the domain in which to add noise and ask how this choice affects the utility cost.

In the setup for one component, an encoder maps a signal $x\in\mathcal F$ to a representation $y=E(x)\in\mathcal G$. A mechanism replaces it by $\tilde y=h(y)+n$, where $h:\mathcal G\to\mathcal G$ is deterministic and $n$ is random noise, independent of $x$. A decoder outputs the \emph{release} $\tilde x=D(\tilde y)\in\mathcal F$. The map $h$ covers the common edits: the identity (noise only), a constant (removal), and a projection onto a bounded set (clipping). We write ``$+$'' for the way two signals or two representations combine: addition of waveforms or spectra, or multiplication of magnitudes, which becomes addition in the log domain. Formally, $(\mathcal F,+)$ and $(\mathcal G,+)$ are abelian groups, with inverses written ``$-$''. When we add Laplace or Gaussian noise, $\mathcal G=\R^d$.

With independent $\Lap(b)$ noise, $\tilde y$ is the Laplace mechanism applied to $h\circ E$, which has the $\ell_1$ sensitivity $S=\sup_{(x,x')\in\mathcal N}\lVert h(E(x))-h(E(x'))\rVert_1$, so $\tilde y$ is $(S/b)$-differentially private~\cite{Dwork06-CNS}. The release is a function of $\tilde y$ alone, so by post-processing it is $(S/b)$-differentially private for every decoder $D$. Privacy is thus not dependent on the decoder $D$. However, the decoder controls the sensitivity $S$ and whether the protected signal survives, undistorted, to the released output. 

\begin{definition}[No loss]
\label{def:perfect-reconstruction}
An encoder--decoder pair $(E,D)$ has \emph{no loss} if $D(E(x))=x$ for every $x\in\mathcal F$.
\end{definition}
No loss corresponds to the standard notion of \emph{perfect reconstruction} in speech and audio coding~\cite{backstrom2017speech-p1}. Without noise or edits, the output equals the input. No loss keeps every attribute of the input, including those that no component models, such as health or emotion. Keeping only the modeled components, $E_j(D(E(x)))=E_j(x)$, is a weaker requirement that suffices when the use of the release is known in advance.

\begin{definition}[Calibrated protection]
\label{def:calibration}
A decoder $D$ is \emph{calibrated} if there is an injective homomorphism $\phi:\mathcal G\to\mathcal F$ with $D(y)-D(\tilde y)=\phi(y-\tilde y)$ for all $y,\tilde y\in\mathcal G$.
\end{definition}
Moving the representation by $\Delta$ moves the output by $\phi(\Delta)$, regardless of the starting value, and no non-zero edit is lost in the output. The embedding $\phi$ expresses the representation in the units of the output. A calibrated decoder has retention (\Cref{def:objective}): $D(\tilde y)-D(\tilde y')=\phi(\tilde y-\tilde y')$ vanishes only for $\tilde y=\tilde y'$, so $D$ is injective, and the protected representation can be recovered from the release. With no loss, a calibrated $D$ is also onto, so $E$ is the inverse of $D$, and the encoder itself is the re-extraction function of retention, $R=E$: both round trips of \cref{fig:disentanglement} close.

Calibration constrains the decoder across all of $\mathcal G$, not just on signal representations. Noise may move $\tilde y$ to values the encoder never produces, and the decoder may respond unpredictably unless specifically designed for it.
A practical example is the coefficients of linear prediction, which may become unstable for synthesis with small perturbations. Correspondingly, speech codecs use line spectral frequencies which are robust to perturbations~\cite{backstrom2017speech-p1}. %
The decoder thus needs to be designed to handle noisy representations.

With no loss and a calibrated decoder, the release follows from the representation: by calibration, $D(\tilde y)-D(y)=\phi(\tilde y-y)$, and $D(y)=D(E(x))=x$, so
\begin{align}
  \tilde x = x+\phi\big(h(y)-y\big)+\phi(n).
  \label{eq:one-release}
\end{align}
The release differs from the input by the deterministic edit and the noise, both as declared, and by nothing else. The utility cost of the protection can therefore be computed before any signal is processed. Let a task loss $L(\tilde x)$, such as a perceptual distance or a recognition loss, measure the utility that the release loses, with its smallest value at $\tilde x=x$. Its gradient then vanishes at $x$, and for small changes $L$ is approximated by the quadratic utility cost $U=\Exp[(\tilde x-x)^\top Q(\tilde x-x)]$, where $Q$ is half the Hessian of $L$ at $x$, averaged over the signals, and positive semi-definite. The average is needed: weights taken from the current signal would make the noise scale a function of the input, and the scale would leak. The squared error is the special case $Q=I$, for which the approximation is exact. With $\mathcal F=\R^n$, $\mathcal G=\R^d$, $\phi(v)=Av$, $h$ the identity, and Laplace noise of budget $\varepsilon$, that is, $b=S/\varepsilon$, \cref{eq:one-release} gives $\tilde x-x=An$, and since the coordinates of $n$ are independent with zero mean and variance $2b^2$,
\begin{align}
  U=\frac{2\,w\,S^2}{\varepsilon^2},\qquad w:=\tr\big(A^\top QA\big).
  \label{eq:price}
\end{align}

The product $wS^2$ is thus the figure of merit of a transform: a good transform moves the secret into coordinates that matter little for utility. In the running example of \Cref{sec:objective}, let the speaker component have sensitivity $S_1=1$ and utility weight $w_1=\num{0.01}$, and the content component $S_2=\num{0.2}$ and $w_2=1$: a fifth of the sensitivity, and noise that costs a hundred times more. The numbers are illustrative. Treated as one component, the representation has $S\le\num{1.2}$ and $w=\num{1.01}$, and \cref{eq:price} gives $U=\num{2.91}/\varepsilon^2$.
The remaining question is how the sensitivity is split across components.

\section{Multiple components}
\label{sec:split}
Using uniform protection across the whole signal is wasteful when sensitivity and utility vary across the representation. We can thus split the signal into components and protect each one separately. 
Let the encoder $E=(E_1,\ldots,E_N)$ map the signal to $N$ components $y_k=E_k(x)\in\mathcal G_k$, each an abelian group, and the decoder outputs $D(y_1,\ldots,y_N)\in\mathcal F$. The index covers any partition of the signal, including attributes (such as phonemes, intonation, and speaker) and time windows.

\begin{definition}[Component-wise mechanism]
\label{def:mechanism}
For each component $k$, let $h_k:\mathcal G_k\to\mathcal G_k$ be deterministic, and let $n_k$ be random noise, independent of $x$ and of the other components' noise. The \emph{component-wise mechanism} replaces every component by $\tilde y_k=h_k(y_k)+n_k$, and the release is $\tilde x=D(\tilde y_1,\ldots,\tilde y_N)$.
\end{definition}
A component with $h_k$ the identity and $n_k=0$ is \emph{untouched}. In terms of the sensitivities in \cref{eq:sensitivity}, the budget is complete (\Cref{def:complete}) when every component with $S_k>0$ receives noise; an untouched component with $S_k>0$ lies outside the budget.

\begin{proposition}[Budgets add up, for any decoder]
\label{prop:privacy}
Let $\mathcal G_k=\R^{d_k}$, let $n_k$ have independent $\Lap(b_k)$ coordinates, and define the component sensitivities
\begin{align}
  S_k := \sup_{(x,x')\in\mathcal N}\big\lVert h_k(E_k(x))-h_k(E_k(x'))\big\rVert_1 .
  \label{eq:sensitivity}
\end{align}
Then, for every decoder $D$, the release $\tilde x$ is $\varepsilon$-differentially private with respect to $\mathcal N$, where
\begin{align}
  \varepsilon = \sup_{(x,x')\in\mathcal N}\sum_{k=1}^N\frac{\lVert h_k(E_k(x))-h_k(E_k(x'))\rVert_1}{b_k}
  \;\le\; \sum_{k=1}^N\frac{S_k}{b_k}.
  \label{eq:eps}
\end{align}
A component with $S_k=0$ may be left without noise.
\end{proposition}
\begin{proof}
Write $u_k=h_k(E_k(x))$ and $u'_k=h_k(E_k(x'))$. The density of $\tilde y=(\tilde y_1,\ldots,\tilde y_N)$ given $x$ is $\prod_k\prod_i\frac1{2b_k}\exp(-|\tilde y_{k,i}-u_{k,i}|/b_k)$, so by the triangle inequality the ratio of the densities given $x$ and $x'$ is at most $\exp(\sum_k\lVert u_k-u'_k\rVert_1/b_k)$ at every point. The supremum over $\mathcal N$ yields equality in \cref{eq:eps}, and bounding each term by its own supremum yields the inequality. The release depends only on $\tilde y$, so the guarantee carries over by post-processing. For $S_k=0$, the term of component $k$ is zero for every neighboring pair, with or without noise.
\end{proof}

With Gaussian noise $n_k\sim\mathcal N(0,\sigma_k^2I)$ and $\ell_2$ sensitivities, the same argument gives $\rho$-zero-concentrated differential privacy with $\rho\le\sum_kS_k^2/(2\sigma_k^2)$~\cite{Bun16-CDP}. Each component thus spends its own share, $\varepsilon_k=S_k/b_k$, and the sum of the shares is the complete budget of the signal.

\subsection{Non-interaction and additive decoding}

With several components, the noise of one component must reach the output in the same way, regardless of what the other components hold. Otherwise, its utility cost depends on data that the mechanism does not control.

\begin{definition}[Non-interacting components]\label{def:independence}
    A decoder $D$ has \emph{non-interacting components} if the change in
the decoded output caused by modifying component \(h\) depends only on
the original and modified values of that component. Formally, for each $h\in\{1,\ldots,N\}$, there exists a function $f_h:\mathcal G_h\times\mathcal G_h\to\mathcal F$ such that for all $y_1\in\mathcal G_1,\ldots,y_N\in\mathcal G_N$ and all $\tilde y_h\in\mathcal G_h$,
    \begin{align}\label{eq:independence}
        D(\ldots,y_h,\ldots) - D(\ldots,\tilde y_h,\ldots) = f_h(y_h,\tilde y_h).
    \end{align}
\end{definition}
Non-interaction alone does not fix the units: scaling $D$ by a constant can be compensated in the functions $f_h$, and a function $f_h$ that vanishes for some $y_h\neq\tilde y_h$ discards noise. We therefore extend \Cref{def:calibration} to every component: the components are \emph{calibrated} if for every $k$ there is an injective homomorphism $\phi_k:\mathcal G_k\to\mathcal F$ with $f_k(y_k,\tilde y_k)=\phi_k(y_k-\tilde y_k)$.

\begin{theorem}[Non-interaction means a sum over components]\label{thm:separability}
(i)~A decoder $D$ has non-interacting components if and only if there are functions $g_k:\mathcal G_k\rightarrow \mathcal F$ and a constant $b\in\mathcal F$ with
\begin{align}
  D(y_1,\,\ldots,\,y_N) = b + \sum_{k=1}^N g_k(y_k).
  \label{eq:separable}
\end{align}
(ii)~Its components are moreover calibrated if and only if it has \emph{additive decoding},
\begin{align}
  D(y_1,\ldots,y_N) = b + \sum_{k=1}^N \phi_k(y_k)
  \label{eq:additive-decoding}
\end{align}
with injective homomorphisms $\phi_k:\mathcal G_k\to\mathcal F$ and $b=D(e_1,\ldots,e_N)$, where $e_k$ is the identity of $\mathcal G_k$ (the element with $a+e_k=a$ for all $a$, such as silence, or unit gain for multiplicative composition).
\end{theorem}
\begin{proof}
(i)~($\Leftarrow$) With \cref{eq:separable}, the difference in \cref{eq:independence} is $g_h(y_h)-g_h(\tilde y_h)$. ($\Rightarrow$) Fix reference values $e_k\in\mathcal G_k$, put $b:=D(e_1,\ldots,e_N)$, and change the components from $e_k$ to $y_k$ one at a time. Since \cref{eq:independence} holds regardless of the other components, changing component $k$ adds $f_k(y_k,e_k)$ to the output, and the changes add up to $D(y)=b+\sum_kf_k(y_k,e_k)$. This is \cref{eq:separable} with $g_k(t):=f_k(t,e_k)$. (ii)~($\Rightarrow$) Take the identities $e_k$ as the reference values in~(i). Then $g_k(t)=f_k(t,e_k)=\phi_k(t-e_k)=\phi_k(t)$, and \cref{eq:separable} becomes \cref{eq:additive-decoding}. ($\Leftarrow$) Inserting \cref{eq:additive-decoding} into \cref{eq:independence} gives $\phi_h(y_h)-\phi_h(\tilde y_h)=\phi_h(y_h-\tilde y_h)$, since $\phi_h$ is a homomorphism.
\end{proof}

The embeddings $\phi_k$ allow components to live in different spaces. The classic source--filter model of speech~\cite{fant1971acoustic-p1}, for example, splits speech into a spectral envelope, a fundamental frequency, and a residual~\cite{backstrom2017speech-p1}. The three differ in dimension and combine by multiplication and convolution, yet the embeddings map them into one space where they add. Calibration thus costs no generality, because any decoder of the form \cref{eq:separable} with injective $g_k$ becomes calibrated once the values of component $k$ are relabeled by their images $g_k(y_k)$. Additive decoding is therefore, up to such relabeling, the only decoder with non-interacting components. The argument is algebraic, holds for any abelian group, and requires no assumption on how the components are distributed. The group operation of $\mathcal F$ must, however, be fixed by the signal domain, such as addition of waveforms or of log-mel spectra, before the decoder is analyzed; if it could be chosen afterward, every bijective decoder would become additive.

Retention (\Cref{def:objective}) asks an additive decoder one thing more than calibration. To recover every component from the release $b+\sum_k\phi_k(\tilde y_k)$, the images $\phi_k(\mathcal G_k)$ must form a direct sum, so that each element of their sum has only one decomposition. With $\phi_1=\phi_2$ the identity, for example, the release $\tilde y_1+\tilde y_2$ does not determine $\tilde y_1$.

When the images overlap, that is, when they do not form a direct sum, noise in one component also moves the release in directions that another component uses. This determines what selective protection protects when it adds noise only to the speaker component. With retention, the images do not overlap, and an untouched component with $S_j>0$ defeats any finite budget (\Cref{sec:objective}).

\begin{corollary}[Noise in one component]
\label{cor:onecomponent}
Let $D$ be additive, and let only component $k$ receive noise, with $\mathcal G_k=\R^{d_k}$, $\phi_k$ linear and injective with image $V_k$, and $\Lap(b_k)$ noise. Write the release as $\tilde x=m(x)+\phi_k(n_k)$ with $m(x)=b+\sum_{j\neq k}\phi_j(h_j(y_j))+\phi_k(h_k(y_k))$. If $m(x)-m(x')\in V_k$ for all $(x,x')\in\mathcal N$, the release is $\varepsilon$-differentially private with
\begin{align}
  \varepsilon=\frac1{b_k}\sup_{(x,x')\in\mathcal N}\big\lVert\phi_k^{-1}\big(m(x)-m(x')\big)\big\rVert_1\le\frac{S_k+\tau_k}{b_k},
  \label{eq:cover-eps}
\end{align}
where the \emph{cross-talk} $\tau_k$ is the supremum over $\mathcal N$ of the $\ell_1$ norm of $\phi_k^{-1}$ applied to the difference of the other components' contributions. If $m(x)-m(x')\notin V_k$ for some neighboring pair, no finite $\varepsilon$ holds.
\end{corollary}
\begin{proof}
If the differences lie in $V_k$, the release lies in the same affine subspace $m(x)+V_k$ for both neighbors, and in the coordinates $\phi_k^{-1}$ it is the Laplace mechanism with the sensitivity in \cref{eq:cover-eps}~\cite{Dwork06-CNS}; the triangle inequality splits it into $S_k$ and $\tau_k$. Otherwise, the releases of the two neighbors lie in disjoint affine subspaces, and the subspace containing the observation identifies the input.
\end{proof}

Noise in one component protects another component's cross-talk only when the two overlap in the output, and never when the cross-talk lies outside the image of the noise, however large the noise. Selective protection is thus the corner case of the component-wise mechanism in which the budget is finite only by such overlap. Giving every component with $S_k>0$ its own noise removes this dependence.

By \Cref{thm:separability}, a decoder that is not a sum over its components makes the effect of an edit depend on the other components. For example, the decoder $D(y_1,y_2)=y_1+y_2+\alpha y_1y_2$ with $\alpha\neq0$ gives $D(y_1,u)-D(\tilde y_1,u)=(y_1-\tilde y_1)(1+\alpha u)$: the effect of noise in component~1 depends on the value $u$ of component~2. Such a decoder keeps the privacy guarantee of \Cref{prop:privacy}, which holds for any decoder. Its utility cost, however, depends on the signal and must be measured on data. For an additive decoder, in contrast, the change that the noise causes in the release, and its utility cost, follow from the noise scales alone, before any signal is processed.

\begin{proposition}[The release and its utility cost]
\label{prop:utility}
Let $(E,D)$ have no loss, and let $D$ have non-interacting, calibrated components. (i)~The release of the component-wise mechanism is
\begin{align}
  \tilde x = x+\sum_{k=1}^N\phi_k\big(h_k(y_k)-y_k\big)+\sum_{k=1}^N\phi_k(n_k).
  \label{eq:release}
\end{align}
(ii)~Let, moreover, $\mathcal F=\R^n$, $\mathcal G_k=\R^{d_k}$ and $\phi_k(v)=A_kv$, and let the noise $n_k$ have zero mean and variance $v_k$ per coordinate, independently across coordinates. Then
\begin{align}
  U = \delta^\top Q\,\delta + \sum_{k=1}^N v_k w_k,
  \qquad w_k:=\tr\big(A_k^\top QA_k\big),
  \label{eq:utility}
\end{align}
where $\delta=\sum_kA_k(h_k(y_k)-y_k)$ is the deterministic edit; $\delta=0$ when every $h_k$ is the identity.
\end{proposition}
\begin{proof}
(i)~By \cref{eq:additive-decoding}, $\tilde x-D(y)=\sum_k[\phi_k(\tilde y_k)-\phi_k(y_k)]=\sum_k\phi_k(\tilde y_k-y_k)$, and $D(y)=D(E(x))=x$. (ii)~By \cref{eq:release}, $\tilde x-x=\delta+\sum_kA_kn_k$. The cross terms between $\delta$ and the noise vanish because the noise has zero mean, and those between components vanish because the noise is independent across components. Each remaining term is $\Exp[n_k^\top A_k^\top QA_kn_k]=v_k\tr(A_k^\top QA_k)$.
\end{proof}

The weight $w_k$ is a property of the decoder and the utility measure alone: it quantifies the cost of one unit of noise variance in component $k$ in the release. Privacy and utility cost are now both sums over the components, \cref{eq:eps,eq:utility}, with two numbers per component, $S_k$ and $w_k$.

\subsection{Approximate decoders}

Learned decoders are not exactly additive. To cover them, the outputs must admit a notion of closeness, so let $\mathcal F$ carry a translation-invariant norm $\lVert\cdot\rVert$; for $\mathcal F=\R^n$ we use the Euclidean norm.

\begin{definition}[Approximately non-interacting components]
\label{def:approx-independence}
$D$ is \emph{$\kappa$-non-interacting} if for every $h$, every $y_h,\tilde y_h\in\mathcal G_h$, and every two settings $u,v$ of the remaining components,
\begin{align}
  \big\lVert[D(u,y_h)-D(u,\tilde y_h)] - [D(v,y_h)-D(v,\tilde y_h)]\big\rVert \le \kappa,
  \label{eq:approx-independence}
\end{align}
and moreover, with each $\mathcal G_k$ an abelian group, \emph{$\kappa$-calibrated} if there are injective homomorphisms $\phi_k:\mathcal G_k\to\mathcal F$ with $\lVert[D(u,y_h)-D(u,\tilde y_h)]-\phi_h(y_h-\tilde y_h)\rVert\le\kappa$ for every such $h,u,y_h,\tilde y_h$.
\end{definition}
\begin{theorem}[Stability]
\label{thm:stability}
(i)~If $D$ is $\kappa$-non-interacting, there is a decoder $A$ of the form \cref{eq:separable} with $\lVert D(y)-A(y)\rVert\le N\kappa$ for every $y\in\mathcal G_1\times\cdots\times\mathcal G_N$. If $D$ is $\kappa$-calibrated, $A$ may be taken to be an additive decoder, $A(y)=b+\sum_k\phi_k(y_k)$. If, moreover, $(E,D)$ has no loss, the release of the component-wise mechanism (ii)~keeps the privacy guarantee of \Cref{prop:privacy} unchanged, (iii)~equals the right-hand side of \cref{eq:release} up to an error $e$ with $\lVert e\rVert\le N\kappa$ for every draw of the noise, and (iv)~under the conditions of \Cref{prop:utility} has a utility cost $U$ with
\begin{align}
  \big|\sqrt U-\sqrt{U_{\mathrm{add}}}\big|\le N\kappa\sqrt{\lambda_{\max}(Q)},
\end{align}
where $U_{\mathrm{add}}$ is the utility cost in \cref{eq:utility} and $\lambda_{\max}(Q)$ the largest eigenvalue of $Q$.
\end{theorem}
\begin{proof}
(i)~Change the components one at a time as in the proof of \Cref{thm:separability}, from reference values $e_k$ (the identities, in the calibrated case), and let $A(y):=b+\sum_kg_k(y_k)$ with $b:=D(e_1,\ldots,e_N)$ and $g_k(t):=D(e_1,\ldots,t,\ldots,e_N)-b$. By \cref{eq:approx-independence}, with the other components of $v$ at their reference values, each change differs from $g_k(y_k)$ by at most $\kappa$, regardless of the other components, and the $N$ errors add up to at most $N\kappa$. In the calibrated case, the second inequality of \Cref{def:approx-independence} gives the same with $\phi_k(y_k)$ in place of $g_k(y_k)$. (ii)~\Cref{prop:privacy} holds for every decoder. (iii)~Apply the edits $\Delta_k=\tilde y_k-y_k$ one component at a time, as in~(i): each adds $\phi_k(\Delta_k)$ up to an error of norm at most $\kappa$, and $D(E(x))=x$. (iv)~Write $\tilde x-x=d+e$, with $d$ the additive part. The map $z\mapsto(\Exp[z^\top Qz])^{1/2}$ is a seminorm on random vectors, so by the triangle inequality $\sqrt U$ differs from $\sqrt{U_{\mathrm{add}}}$ by at most $(\Exp[e^\top Qe])^{1/2}\le\sqrt{\lambda_{\max}(Q)}\,N\kappa$.
\end{proof}

The requirements are thus not all-or-nothing. A decoder with a small defect loses no privacy and only a bounded part of the predictability of the utility cost. The defect is also a quantity that a decoder can be trained against: on a convex set of component values of diameter $\gamma$, a decoder with $\lVert\partial D/\partial y_k-\Phi_k\rVert\le\eta$, where $\Phi_k$ is the linear map $\phi_k$, is $\kappa$-calibrated with $\kappa\le\eta\gamma$ by the mean value inequality. The set must contain the noisy values the mechanism produces, not just the signal representations.

A decoder with loss can be given no loss by one more component, the \emph{residual} $r=x-D(E(x))$: the encoder $E'(x)=(E(x),r)$ and the decoder $D'(y,r)=D(y)+r$ have no loss, $D'$ is calibrated in $r$ with the identity as embedding, and the interaction among the original components is unchanged, so \Cref{thm:stability} bounds its effect. The residual carries everything the decoder misses, including the protected attribute, and as an additional component, it receives its own sensitivity and budget. A practical system would not keep it, since it undoes the disentanglement, but it shows that no loss can always be restored, at the price of a budget for what the decoder misses.

\subsection{Two ways to split: attributes and time}
\label{sec:two-splits}

The results above hold for any partition, including the split over time. There, additive decoding is overlap-add, the standard way to resynthesize speech from windows, and no loss holds when the windowed segments add up to the input~\cite{backstrom2017speech-p1,bosi2002introduction-p1}. A decoder whose receptive field or recurrent state spans several windows has an interaction defect, since noise in one window changes how another is synthesized, and redacting some segments while releasing the rest as is corresponds to selective protection. Two consequences are specific to time. First, the budget grows with the length of the signal.

If a component consists of $T$ windows with independent noise per window, and the change between neighbors reaches $s$ in each of at most $m\le T$ windows, the component has $\ell_1$ sensitivity $S\le ms$ and $\ell_2$ sensitivity $S\le\sqrt m\,s$, because these norms of a sequence are the sum of the per-window norms and the root of the sum of their squares. A secret that lasts the utterance has $m=T$.

An utterance-level secret, such as the speaker or the recording environment, thus needs a budget that grows with the number of windows, linearly for Laplace noise and with its square root for Gaussian noise; for utterances of hundreds of windows, the Gaussian accounting is essential. An event-level secret, such as a spoken name, needs a budget that depends only on its length~\cite{Dwork10-CO,Kellaris14-WEV}. The second consequence is that the first step of our argument, the choice of a transform, applies along the time axis as well.

A secret that lasts the utterance, however, does not always need a budget that grows with $T$. If the speaker moves every window of component $k$ by the same vector $v$, the same noise vector added to every window suffices: the windows then repeat both $v$ and the noise, so together they reveal no more than one window, whatever $T$. Voice-conversion systems with one speaker embedding per utterance are of this kind~\cite{Qian19-AVC,Champion22-DIS}. In general, let the differences between neighbors, $E_k(x)-E_k(x')$, lie in a subspace $V$ of the sequences of component $k$, with orthonormal basis $B$, and let $B_\perp$ be a basis of its orthogonal complement. In the coordinates $(B^\top y_k, B_\perp^\top y_k)$, which are fixed and invertible and hence post-processing, the second part is equal for neighbors and needs no noise, and the first receives the Laplace or Gaussian mechanism with sensitivity $B^\top E_k$. The mean over time thus concentrates an utterance-level secret, as the encoder concentrates the speaker in one component. Whether a real secret is concentrated in this way must be measured; any part of its change outside $V$ needs noise of its own.

In a streaming system, which must be causal, the encoder and the map $h_k$ for a window may depend on what was released for earlier windows, as in a predictor that runs on its own output. With sensitivities taken as suprema over earlier releases, the budgets still add by adaptive composition~\cite{Dwork14-AFD,Bun16-CDP}. The same holds when the noise scales of a window are chosen from earlier releases, as long as the budget of each window is fixed; the noise may then follow, for example, a spectral envelope estimated from the last release.

Additive decoding is thus the structure under which the utility cost is a sum over the components, for attributes and for time alike. The remaining question is how to choose the noise of each component.

\section{Dividing the budget}
\label{sec:alloc}

With privacy and utility costs both summed over the components, choosing the noise is a small optimization problem: minimize the utility cost for a given budget. Throughout this section, the decoder is additive without loss, as in \Cref{prop:utility}. We write $\mathcal K_+$ for the components with $S_k>0$ and $w_k>0$. Components with $S_k=0$ need no noise, and components with $S_k>0$ and $w_k=0$ do not affect the utility measure and can be removed.

\begin{theorem}[Optimal division]
\label{thm:division}
(i)~Among component-wise Laplace mechanisms with budget $\sum_{k\in\mathcal K_+}S_k/b_k\le\varepsilon$, the noise part of the utility cost, $\sum_k2b_k^2w_k$, is smallest for
\begin{align}
  b_k^\star = \frac{\Lambda}{\varepsilon}\Big(\frac{S_k}{w_k}\Big)^{1/3},\qquad
  \Lambda := \sum_{j\in\mathcal K_+}w_j^{1/3}S_j^{2/3},
  \label{eq:laplace-opt}
\end{align}
with minimum $U^\star=2\Lambda^3/\varepsilon^2$. (ii)~Let $n_k\sim\mathcal N(0,\sigma_k^2I)$, and let $S_k$ be the $\ell_2$ sensitivities. Under the budget $\sum_kS_k^2/(2\sigma_k^2)\le\rho$, the noise part of the utility cost, $\sum_k\sigma_k^2w_k$, is smallest for
\begin{align}
  \sigma_k^{\star2}=\frac{\Gamma}{2\rho}\,\frac{S_k}{\sqrt{w_k}},\qquad
  \Gamma:=\sum_{j\in\mathcal K_+}S_j\sqrt{w_j},
\end{align}
with minimum $U^\star=\Gamma^2/(2\rho)$. (iii)~At either optimum, every component's share of the budget equals its share of the utility cost: with $\varepsilon_k=S_k/b_k^\star$ and $u_k=2w_kb_k^{\star2}$,
\begin{align}
  \frac{\varepsilon_k}{\varepsilon}=\frac{u_k}{U^\star}=\frac{w_k^{1/3}S_k^{2/3}}{\Lambda},
\end{align}
and with $\rho_k=S_k^2/(2\sigma_k^{\star2})$ and $u_k=w_k\sigma_k^{\star2}$, $\rho_k/\rho=u_k/U^\star=S_k\sqrt{w_k}/\Gamma$.
\end{theorem}
\begin{proof}
(i)~For any admissible $b$, H\"older's inequality with exponents $3$ and $3/2$ gives
\begin{align}
  \Lambda&=\sum_k\big(w_kb_k^2\big)^{1/3}\Big(\frac{S_k}{b_k}\Big)^{2/3}
  \le\Big(\sum_kw_kb_k^2\Big)^{1/3}\Big(\sum_k\frac{S_k}{b_k}\Big)^{2/3} \nonumber\\
  &\le\Big(\sum_kw_kb_k^2\Big)^{1/3}\varepsilon^{2/3},
\end{align}
so $\sum_k2w_kb_k^2\ge2\Lambda^3/\varepsilon^2$. Equality in H\"older's inequality requires $w_kb_k^2\propto S_k/b_k$, that is, $b_k\propto(S_k/w_k)^{1/3}$, and equality in the budget fixes the constant: with $b_k=c(S_k/w_k)^{1/3}$, $\sum_kS_k/b_k=\Lambda/c=\varepsilon$. (ii)~By the Cauchy--Schwarz inequality,
$\Gamma=\sum_k(\sigma_k\sqrt{w_k})(S_k/\sigma_k)\le(\sum_kw_k\sigma_k^2)^{1/2}(\sum_kS_k^2/\sigma_k^2)^{1/2}\le(\sum_kw_k\sigma_k^2)^{1/2}(2\rho)^{1/2}$, with equality when $\sigma_k\sqrt{w_k}\propto S_k/\sigma_k$; the budget fixes the constant. (iii)~Insert the optimal noise into the shares: for Laplace noise, both are proportional to $w_k^{1/3}S_k^{2/3}$, and for Gaussian noise to $S_k\sqrt{w_k}$.
\end{proof}

Each component thus receives its own privacy level and its own utility cost, and the two are tied. A component that matters for utility receives less noise relative to its sensitivity and so spends more of the budget, while a component with little cross-talk receives little noise in any case. The split never costs more utility than a single noise scale.
One noise scale $b$ for all components, with the budget $\sum_kS_k/b=\varepsilon$, costs $2\big(\sum_kw_k\big)\big(\sum_kS_k\big)^2/\varepsilon^2$, which is \cref{eq:price} for the signal as one component, and H\"older's inequality with exponents $3$ and $3/2$ gives
\begin{align}
  \Lambda^3\le\Big(\sum_{k}w_k\Big)\Big(\sum_{k}S_k\Big)^2,
\end{align}
with equality if and only if the ratio $S_k/w_k$ is the same for all components. The price of the signal as one component is therefore an upper bound on the price of its components, and the split gains exactly when sensitivity and utility weight are distributed differently over the components. In the running example, with $S=(1,\num{0.2})$ and $w=(\num{0.01},1)$, \Cref{thm:division} gives $b_1^\star=\num{2.59}/\varepsilon$ for the speaker and $b_2^\star=\num{0.326}/\varepsilon$ for the content, with budget shares of \qty{39}{\percent} and \qty{61}{\percent}, and $U^\star=\num{0.346}/\varepsilon^2$. One noise scale costs $\num{2.91}/\varepsilon^2$, \num{8.4} times as much, and noise on the speaker component alone gives no finite budget, since $S_2>0$.

The same division applies to time windows: one noise scale for all windows is optimal only if $S_t/w_t$ is the same in every window. If several attributes are protected, each with its own neighbors, sensitivities $S_k^{(m)}$ and budget $\varepsilon_m$, the division minimizes $\sum_kw_k/t_k^2$ over $t_k=1/b_k>0$ subject to the linear constraints $\sum_kS_k^{(m)}t_k\le\varepsilon_m$, a convex problem. Two numbers per component, its sensitivity and its utility weight, thus fix the noise that protects the signal at the lowest utility cost.

\section{Sensitivity when attributes are correlated}
\label{sec:coupling}

The division needs the sensitivities $S_k$, and these depend on the neighbors. For speech, their choice is the difficult part. If neighbors are arbitrary pairs of utterances by different speakers, every component has its full range as sensitivity, and the content component needs so much noise that nothing intelligible remains. The pairs should instead be ``the same utterance by another speaker''. This is not a well-defined operation on signals, because what a speaker says and how they say it are not independent. Differential privacy protects the difference between neighbors, not inferences that follow from correlations between the secret and other data~\cite{Kifer11-NFL}. Pufferfish privacy therefore makes the distribution of the data part of the definition~\cite{Kifer14-PUF}, and we make the assumed relation between speakers explicit in the same way.

\begin{definition}[Speaker coupling]
\label{def:coupling}
Let $a\in\mathcal A$ be the protected attribute and $P_a$ the distribution of the input given $a$. A \emph{speaker coupling} is a family of measurable maps $T_{aa'}:\mathcal F\to\mathcal F$, one for each pair $a\neq a'$, such that $T_{aa'}(X)\sim P_{a'}$ when $X\sim P_a$. Its neighbors are $\mathcal N_T=\{(x,T_{aa'}(x)):a\neq a',\,x\in\operatorname{supp}P_a\}$.
\end{definition}

The map $T_{aa'}$ is an idealized voice conversion: it carries the speech of $a$ to speech of $a'$ and preserves its distribution. Correlated attributes are part of $T_{aa'}$. If speaker $a'$ realizes a vowel differently, or tends to speak faster, $T_{aa'}$ changes these properties too, and the content and pitch components move with them.

\begin{lemma}[From couplings to Pufferfish privacy]
\label{lem:pufferfish}
If a mechanism $M$ is $\varepsilon$-differentially private with respect to $\mathcal N_T$, then for every pair $a\neq a'$ and every measurable $\mathcal S$,
\begin{align}
  \Pr[M(X)\in\mathcal S\mid a]\le e^{\varepsilon}\Pr[M(X)\in\mathcal S\mid a'],
\end{align}
that is, $M$ is $\varepsilon$-Pufferfish private~\cite{Kifer14-PUF} for the secret pairs $(a,a')$ under the data distributions $(P_a)_{a\in\mathcal A}$.
\end{lemma}
\begin{proof}
Let $X\sim P_a$, so that $X'=T_{aa'}(X)\sim P_{a'}$. Then
$\Pr[M(X)\in\mathcal S\mid a]=\Exp_{X\sim P_a}\Pr[M(X)\in\mathcal S]\le e^{\varepsilon}\Exp_{X\sim P_a}\Pr[M(T_{aa'}(X))\in\mathcal S]=e^{\varepsilon}\Pr[M(X')\in\mathcal S\mid a']$.
\end{proof}
For zero-concentrated differential privacy, the same holds for the R\'enyi divergences of the conditional output distributions, by the joint quasi-convexity of the R\'enyi divergence~\cite{vanErven14-RD}.

With $\mathcal N_T$, the sensitivity of component $k$ becomes
\begin{align}
  S_k(T)=\sup_{a\neq a'}\;\sup_{x\in\operatorname{supp}P_a}\big\lVert h_k(E_k(x))-h_k(E_k(T_{aa'}(x)))\big\rVert_1,
  \label{eq:coupled-sensitivity}
\end{align}
the largest change of component $k$ when the same speech is spoken by another speaker. This is the cross-talk of component $k$, made precise. With perfect disentanglement, $T_{aa'}$ changes only the speaker component, and $S_k(T)=0$ for every other component; noise on the speaker component alone then suffices, which is the assumption of~\cite{Han20-VI,Ngong26-DPV}. A positive $S_k(T)$ for a content or pitch component measures how far the correlations of the source defeat the separation. Many couplings satisfy \Cref{def:coupling}, and the budget depends on the choice; for a single query, the coupling that minimizes \cref{eq:coupled-sensitivity} gives the Wasserstein mechanism~\cite{Song17-PMC}. For several components, the coupling must be the same for all, since \cref{eq:eps} sums over one neighboring pair.

The guarantee with a coupling is of a different kind from the worst case: it is conditional on the model $(P_a)_a$. If the real data do not follow the assumed distributions, or if the supremum in \cref{eq:coupled-sensitivity} is underestimated, the guarantee does not hold. An estimate of a supremum from a sample is a lower bound, and a correlation absent from the sample is not bounded by it. Synthetic data hide such correlations by construction: mixtures of clean speech and independently recorded noise contain no dependence between the two, whereas real talkers raise their vocal effort and fundamental frequency in noise~\cite{Junqua93-LR,Brumm11-LE}, so that the speech itself carries information about the environment. There is a model-free alternative. If $h_k$ clips the component to a box of side $2\beta_k$, then $S_k\le2\beta_kd_k$ for every neighbor relation, and \Cref{prop:privacy} holds without any assumption on the data, as in local differential privacy~\cite{Kasiviswanathan11-LDP}. It is expensive: clipping adds the deterministic error $\delta$ of \cref{eq:utility}, and for a content component the box must be large.

The sensitivities are thus defined once the assumed relation between speakers is stated, and the choice between a cheap, model-conditional guarantee and an expensive, unconditional one is explicit.

\section{Experiments: voice conversion}
\label{sec:vc}

The theory identifies the quantities that determine privacy and utility cost: the loss of the encoder--decoder pair, the interaction and calibration defects of the decoder, and the cross-talk between components. We measure them on voice-conversion systems, in the setting of \Cref{fig:disentanglement}, whose decoder, a neural vocoder, is neither additive nor without loss. The measurements answer four questions: how far the decoders are from the requirements, whether the release keeps what the system intends to keep, whether it reveals more about the speaker than intended, and what a complete budget buys against an edit of the speaker component alone.

\subsection{Systems, measurement domain and data}
\label{sec:vc-systems}
We use three systems from the VoicePrivacy 2024 Challenge~\cite{Tomashenko24-VPC2024}. The baseline B2, which we call \emph{McAdams}, raises the angles of the poles of an LPC envelope to the power $\alpha$, the McAdams coefficient, in every frame~\cite{Patino21-McAdams}, with $\alpha$ drawn per utterance from $[0.5,0.9]$. Instead of the Kaldi-based B1, we use the two ASR-bottleneck systems from the same challenge~\cite{Champion22-DIS}. Both feed a HiFi-GAN decoder~\cite{Kong20-HiFiGAN} with 256-dimensional bottleneck features of an ASR model (content), the utterance-normalized F0 (pitch), and a one-hot vector over 247 LibriTTS target speakers (speaker). The \emph{continuous} system, equivalent to B1, uses unquantized bottleneck features; the \emph{quantized} system, B6, quantizes them to 48 codewords. The speaker edit of McAdams is the warp; that of the neural systems is a change of target, $e_i\to e_j$, and, for calibration, the path $(1-t)e_i+te_j$.

The group operation is not the addition of waveforms here: in the log-mel domain it is addition of log-magnitudes (i.e., multiplication of magnitudes), so an additive decoder combines its components as filters do in the source--filter model. All quantities are measured in the log-mel domain of a \qty{16}{\kilo\hertz} HiFi-GAN vocoder (80 Slaney bands, 1024-point FFT, \qty{16}{\milli\second} hop), the same vocoder that turns log-mel spectra into waveforms where needed. The data are LibriSpeech dev-clean~\cite{panayotov2015librispeech-p1} with the VoicePrivacy 2024 enrollment and trial lists (29 enrollment and 40 trial speakers), and VCTK~\cite{Veaux17-VCTK} as a corpus the systems were not trained on.

\subsection{How far the decoders are from the requirements}

None of the three decoders meets the requirements, and the neural ones miss them by far (\Cref{tab:checklist}). Without anonymization ($\alpha=1$), McAdams reproduces its input to \qty{-56}{\decibel} in the waveform; the challenge's peak normalization adds only a gain, a constant offset in log-mel. The neural systems cannot reproduce their input at all, because no value of their speaker component is the source speaker. Their vocoder is nearly transparent to a speaker-verification attacker: its copy-synthesis of the input has an equal error rate (EER) of \qty{1.6}{\percent} (\qty{95}{\percent} interval $[0.3,5.4]$) against \qty{1.3}{\percent} for the original speech (\Cref{tab:vc-asv}).

\begin{table}[t]
  \caption{Decoder checklist. Loss: log-mel RMS distance between input and output without anonymization (neural systems: to the closest of six targets). Calibration (Cal.) and interaction (Int.) defects in percent of the effect of a speaker edit. Probe: utterances whose speaker a linear probe identifies among 40 (chance \qty{2.5}{\percent}; input \qty{95}{\percent}). Arrows mark the better direction.}
  \label{tab:checklist}
  \centering
  \tabbodyfont
  \begin{tabular}{@{}lrrrr@{}}
    \toprule
    & \textbf{Loss}\,$\downarrow$ & \textbf{Cal.}\,$\downarrow$ & \textbf{Int.}\,$\downarrow$ & \textbf{Probe}\,$\downarrow$ \\
    & (dB) & (\%) & (\%) & (\%) \\
    \midrule
    McAdams (B2) & \num{0.05} & \num{10} & \num{13} & -- \\
    Continuous (B1) & \num{11.2} & \num{77} & \numrange{62}{86} & \num{11} \\
    Quantized (B6) & \num{13.2} & \num{65} & \numrange{92}{99} & \num{10} \\
    \bottomrule
  \end{tabular}
\end{table}

For McAdams, the effect of the warp on the log-mel spectrum follows the declared envelope change only approximately. At $\alpha=0.9$ (300 utterances), the effect is \qty{6.9}{\decibel} RMS; the calibration defect, the deviation from the declared change, is about a tenth of it, and the interaction defect, the difference when the same edit is applied with another frame's residual, is a little more. At $\alpha=0.5$, the calibration defect rises to \qty{28}{\percent}. The speaker component of the neural systems is constant over an utterance, so with an additive decoder a change of target would shift every frame by the same log-mel vector. Instead, over 8 target pairs and 200 utterances, most of the effect varies with the content, and halfway between two targets the effect is far from half the full effect, so the speaker component is not calibrated either. In terms of \Cref{thm:separability}, none of the three decoders is a sum over its components.

\begin{table*}[t]
  \caption{Speaker linkage and intelligibility: equal error rate (EER; \qty{50}{\percent} is chance) and average local information disclosure (ALID; at most \num{4.86} bits) of a lazy and an adapted attacker, and word error rate (WER). Next to each value, its \qty{95}{\percent} interval from a bootstrap over speakers (two-way for EER), without the variation between fine-tuning runs. Arrows mark the better direction: more privacy for EER and ALID, more utility for WER.}
  \label{tab:vc-asv}
  \centering
  \tabbodyfont
  \begin{tabular}{@{}l*{5}{r@{\,}l}@{}}
    \toprule
    & \multicolumn{4}{c}{\textbf{EER}\,$\uparrow$} & \multicolumn{4}{c}{\textbf{ALID}\,$\downarrow$} & \multicolumn{2}{c}{\textbf{WER}\,$\downarrow$} \\
    \cmidrule(lr){2-5}\cmidrule(lr){6-9}
    & \multicolumn{2}{c}{lazy} & \multicolumn{2}{c}{adapted} & \multicolumn{2}{c}{lazy} & \multicolumn{2}{c}{adapted} & \multicolumn{2}{c}{} \\
    \midrule
    Original & \num{1.3} & \ci{0.1}{6.1} & \num{1.3} & \ci{0.0}{5.6} & \num{4.85} & \ci{4.83}{4.86} & \num{4.85} & \ci{4.84}{4.86} & \num{1.8} & \ci{1.6}{2.0} \\
    McAdams (B2) & \num{20.9} & \ci{16.5}{25.4} & \num{5.2} & \ci{2.7}{8.7} & \num{3.31} & \ci{2.90}{3.64} & \num{4.44} & \ci{3.98}{4.75} & \num{9.6} & \ci{8.3}{10.8} \\
    Continuous (B1) & \num{36.1} & \ci{32.9}{40.2} & \num{20.2} & \ci{16.2}{24.2} & \num{1.41} & \ci{1.16}{1.68} & \num{2.62} & \ci{2.19}{3.03} & \num{2.8} & \ci{2.4}{3.1} \\
    Quantized (B6) & \num{48.8} & \ci{44.5}{52.8} & \num{39.7} & \ci{34.6}{45.1} & \num{0.24} & \ci{0.10}{0.38} & \num{0.45} & \ci{0.30}{0.64} & \num{7.3} & \ci{6.3}{8.5} \\
    \bottomrule
  \end{tabular}
\end{table*}

\subsection{What the release keeps}
The neural systems keep the words, but not their own content component. Re-extracted from converted speech with the systems' own encoder, $\hat y=E(\tilde x)$, the bottleneck features of the continuous system move by \qty{26}{\percent} (relative $\ell_2$) under a change of target, almost as much as resynthesis with an unchanged target already loses (\qty{31}{\percent}; quantized system \qty{46}{\percent}), so the systems cannot show retention for the content component. Word error rates with the challenge's ASR model (wav2vec2-large with a CTC head) rise for all three systems, least for the continuous one and most for McAdams (\Cref{tab:vc-asv}).

\subsection{What the release reveals about the speaker}
None of the systems contains the speaker. To show this, we use an ECAPA-TDNN speaker verifier~\cite{desplanques20_interspeech-p1} trained on VoxCeleb1 and VoxCeleb2, as in the challenge's lazy-informed setting: enrollment and trial speech are anonymized by the same system, enrollment embeddings are averaged per speaker, and trials are scored by cosine similarity. The EER summarizes a one-to-one verification task. We therefore also report the local information disclosure (LID)~\cite{Sterns26-LID} of a one-to-$N$ linkage attack: the information, in bits, that a single anonymized utterance discloses about which of the $N=29$ enrolled speakers produced it. The attacker's scores are converted to likelihood ratios on the dev set, and LID is evaluated on the test set; its average over trials, ALID, is at most $\log_2 29=4.86$ bits.

All three systems raise the EER well above that of the original speech, with the quantized system almost at chance (its interval contains \qty{50}{\percent}). An attacker that adapts to the anonymization recovers part of the identity: fine-tuning the verifier on \qty{17.6}{\hour} of speech from 250 train-clean-360 speakers, anonymized by the system under attack, lowers the EER of every system, while the same fine-tuning on original speech leaves the EER on original speech unchanged (\qty{95}{\percent} interval of the paired difference $[-0.8,0.0]$ percentage points). Against McAdams, the adapted attacker's ALID comes close to that of the original speech. The quantized system, whose EER is close to chance, still discloses information about the speaker in \qty{65}{\percent} of the trials, up to \num{2.5} bits in a single trial, a pattern also observed for the best systems of the challenge~\cite{Sterns26-LID}.

The identity that remains is cross-talk in the sense of \Cref{cor:onecomponent}. A linear speaker probe on the mean and standard deviation of the converted speech's log-mel identifies four to five times as many speakers as chance (\Cref{tab:checklist}; cross-validated, 480 utterances): we replaced the speaker component, but the content and pitch components still carry part of the identity, and no edit of the speaker component reaches it.

\subsection{Dividing the budget}
\label{sec:vc-budget}
Editing the speaker component alone gives no finite budget when the other components carry the speaker. We compare this with a complete budget on the two ASR-bottleneck systems, with Gaussian noise on the content and pitch; the speaker component is the target the mechanism chooses, with zero sensitivity.

We estimate the sensitivities from VCTK, in which the speakers read the same sentences: time alignment through word and phone boundaries gives an empirical coupling (\Cref{def:coupling}), and $S_k^2$ is the largest squared $\ell_2$ distance per second of speech over \num{248134} ordered pairs of 109 speakers. The utility weights $w_k$ are the slopes of the log-mel distortion against the noise variance of each component alone (200 dev utterances). With noise on both components, the distortion is \qtyrange{81}{90}{\percent} of the sum of the single-component distortions, which \Cref{prop:utility} predicts to be equal. \Cref{thm:division} then gives the content \qty{94}{\percent} of the budget in the continuous system and \qty{97}{\percent} in the quantized one, within \qty{2}{\percent} of the distortion of the best numerical division. The share $S_k\sqrt{w_k}/\Gamma$ does not depend on the units of the components, so the cross-talk is mostly in the content: in the running example, $S_2>0$.

\begin{table}[t]
  \caption{Complete budget against speaker-only conversion ($\rho=\infty$) on the continuous system (B1): budget $\rho$ of zero-concentrated differential privacy per second, WER, and EER of an attacker adapted to each condition, with their changes from $\rho=\infty$ (paired; \qty{95}{\percent} intervals from a two-way speaker bootstrap). Mean fix: the utterance mean of the content replaced by the global mean. Arrows mark the better direction.}
  \label{tab:budget}
  \centering
  \tabbodyfont
  \begin{tabular}{@{}lrr@{\,}lr@{\,}l@{}}
    \toprule
    $\rho$ & \textbf{WER}\,$\downarrow$ & \multicolumn{2}{c}{\textbf{EER}\,$\uparrow$} & \multicolumn{2}{c}{\textbf{change}\,$\uparrow$} \\
    (\unit{\per\second}) & (\%) & \multicolumn{2}{c}{(\%)} & \multicolumn{2}{c}{(points)} \\
    \midrule
    $\infty$ & \num{2.6} & \num{20.2} & \ci{15.8}{25.1} & \multicolumn{2}{c}{--} \\
    $\infty$, mean fix & \num{2.8} & \num{23.6} & \ci{19.6}{28.1} & \num[retain-explicit-plus]{+3.5} & \ci{1.5}{5.5} \\
    \num{3e4} & \num{3.1} & \num{22.1} & \ci{17.6}{26.8} & \num[retain-explicit-plus]{+2.0} & \ci{0.4}{3.6} \\
    \num{1e4} & \num{4.5} & \num{25.2} & \ci{20.5}{29.3} & \num[retain-explicit-plus]{+5.0} & \ci{2.9}{6.4} \\
    \num{1e4}, mean fix & \num{4.8} & \num{29.3} & \ci{25.0}{33.5} & \num[retain-explicit-plus]{+9.1} & \ci{6.3}{11.6} \\
    \num{5e3} & \num{9.9} & \num{28.8} & \ci{24.5}{32.9} & \num[retain-explicit-plus]{+8.7} & \ci{6.1}{11.8} \\
    \bottomrule
  \end{tabular}
\end{table}

With an attacker adapted to each condition (\Cref{tab:budget}), the complete budget raises the EER of the continuous system by \num{2.0} points at $\rho=\num{3e4}$ for \num{0.5} points of WER, and by \num{5.0} points at $\rho=\num{1e4}$ for \num{1.9}. Its ALID falls from \num{2.55} to \num{1.75} bits at $\rho=\num{1e4}$ (paired difference \qty{95}{\percent} interval $[-0.92,-0.67]$ bits), and to \num{1.25} bits with the mean fix. The lazy attacker overstates the protection of every condition by \numrange{13}{16} points (all intervals above 8 points). On the quantized system, at an adapted EER of \qty{40}{\percent}, no budget down to $\rho=\num{5e3}$ changes the EER by more than \num{2} points, within the intervals, and the ALID falls by at most \num{0.13} bits.

A fixed transform removes, without retraining, the part of the cross-talk that is constant over an utterance. Replacing the utterance mean of the content by the global mean raises the adapted EER by \num{3.5} points for \num{0.1} points of WER and adds to the noise: at $\rho=\num{1e4}$, the fixed system protects as well as noise alone at $\rho=\num{5e3}$, at half the WER. It lowers the content sensitivity by only \qty{3}{\percent}, since the largest differences between speakers vary within the utterance.

The budgets are finite but large: at $\rho=\num{1e4}$, one second of speech has $\varepsilon\approx\num{1.1e4}$ at $\delta=10^{-5}$~\cite{Bun16-CDP}, which is no practical guarantee. For Gaussian noise, $\rho$ also bounds how well any attacker can tell two neighbors apart: the equal error rate of this test is at least $\Phi(-\sqrt{\rho/2})$, where $\Phi$ is the standard normal distribution function~\cite{Dong22-GDP}. At $\rho=\num{1e4}$, this floor is \qty{1.3}{\percent} for one millisecond of speech, whereas the adapted attacker, given whole utterances, still has an EER of \qty{25}{\percent}; a floor of \qty{25}{\percent} for a ten-second utterance would need $\rho\le\qty{0.09}{\per\second}$. Laplace noise on a speaker embedding alone also needs budgets in the thousands before it protects~\cite{Tsaprazlis26-CSD}. This is the price of the measured cross-talk.

The measurements place current systems on the scale that the theory provides: McAdams is nearly without loss and nearly additive, while the neural systems reproduce nothing exactly and their untouched components identify the speaker.

\section{Discussion}
\label{sec:discussion}

The privacy guarantee of \Cref{prop:privacy} survives any decoder, because the decoder only post-processes the noisy components. The three requirements therefore serve utility: they ensure the noise reaches the release as declared, so the utility cost of privacy is a sum of per-component terms that can be computed and divided in advance.

Whether component-wise noise is optimal is open: \Cref{thm:division} optimizes the noise for a given split, and only within mechanisms that add independent noise to each component. The split matters as much as the noise: a speaker represented once per utterance, in one component, needs its noise only once (\Cref{sec:split}).
When the components' images overlap in the output, noise in one component can mask cross-talk in another (\Cref{cor:onecomponent}), and a mechanism with noise correlated across components, or added directly to the release, may need less total noise. A donor voice chosen by the exponential mechanism, for example, protects a speaker embedding at far smaller budgets than additive noise~\cite{Tsaprazlis26-CSD}, but it changes the release in jumps that calibration cannot express, so its utility cost is not known in advance. A lower bound on the utility cost over all mechanisms with a given budget would settle how much utility the component-wise restriction costs.

The framework puts a price on cross-talk. If the cross-talk of the content component is large, the budget that keeps the content intelligible is large too, as in the systems of \Cref{sec:vc-budget}. With couplings, the guarantee is only as good as the model of how speakers differ, and sensitivities estimated from data cover the speakers over which they were maximized. An infinite budget means that no differential-privacy guarantee holds; the disclosure itself can still be small. The quantized system without noise has no finite budget, yet its adapted EER of \qty{39.7}{\percent} and WER of \qty{7.3}{\percent} (\Cref{tab:vc-asv}) are both better than the \qty{28.8}{\percent} and \qty{9.9}{\percent} of the continuous system at $\rho=\num{5e3}$ (\Cref{tab:budget}); that protection, however, holds against the measured attackers only.

Some questions remain open. Attributes such as the vocal tract and the pitch combine by multiplication, which a log-spectral representation turns into a sum; a component that enters nonlinearly, such as pitch shaping a harmonic spectrum, is not covered. A local form of calibration, in which the partial Jacobian $\partial D/\partial y_k$ equals a fixed embedding along realizable component values, is checkable and can be trained against, but whether a vocoder can meet it is open. Finally, no loss is more than an application needs: output and input need only be indistinguishable to listeners, the \emph{transparency} of speech and audio coding~\cite{bosi2002introduction-p1,backstrom2017speech-p1}. A bounded reconstruction error enters the utility cost as an additional term, but an error that listeners do not perceive can still be read by a machine, and that is exactly what the residual component carries.

\section{Conclusion}
\label{sec:conclusion}

Speech privacy protection should state both what it hides and the utility cost of the protection. We give a disentangled speech signal a complete privacy budget: one differential-privacy budget that accounts for every component and every time window. Unlike selective protection, which edits only the components that carry the secret, it keeps correlated components from defeating the guarantee. Three requirements, no loss, calibrated protection, and non-interaction, force the decoder to be additive, so that the release is the input plus the declared noise and the utility cost is a sum of one term per component and window; a decoder that nearly meets the requirements loses none of the privacy and a bounded part of this predictability. The budget division that minimizes cost has a closed form with equal shares of budget and utility cost for every component. In a two-component example, it lowers the utility cost from $\num{2.91}/\varepsilon^2$ to $\num{0.346}/\varepsilon^2$. On a voice-conversion system, a complete budget raises the equal error rate of an adapted attacker from \qty{20}{\percent} to \qty{25}{\percent} at \num{1.9} points of word error rate, and a fixed transform of the content adds \num{4} points more, although the budget is large. The results give a design rule for privacy-protection systems: fix the task, drop the components it does not need, lower the sensitivity of those it needs, and divide one budget for the whole signal by sensitivity and utility weight. They also give a checklist for decoders, their loss, and their interaction defect, which a service can use to state its protection and utility cost. In other words, noise protects, and disentanglement makes the cost of that protection predictable.

\section*{Acknowledgments}
Work partially funded by the European Union (PSST, GA No. 101168193). Views and opinions expressed are, however, those of the authors only and do not necessarily reflect those of the European Union or the European Research Executive Agency (REA). Neither the European Union nor the granting authority can be held responsible for them.
The calculations presented above were performed using computer resources within the Aalto University School of Science “Science-IT” project.

\section*{Declaration of generative AI and AI-assisted technologies in the writing process}

The authors developed the original idea and subsequently refined it through a dialogue with AI (primarily Claude Opus \num{5.5} Medium). Raw text was generated by AI, but heavily edited and improved by the authors, who take full responsibility for the work.

\balance

\bibliographystyle{IEEEtran}
\bibliography{refs}

\end{document}